# Global Virtual Node-Enhanced Graph Neural Networks for AC Power Flow Prediction

Jen-Hao Teng, *Senior Member, IEEE*, Kuan-Yu Lin

***Abstract*—The inverse AC power flow (PF) Jacobian is generally dense, indicating that power injections can influence voltage states beyond the finite receptive field of local graph neural networks (GNNs). For operating scenarios with identical local inputs but different reference voltages, a conditional lower bound on the mean absolute prediction error is derived. This paper proposes a global virtual node (GVN)-enhanced GNN framework that integrates edge-aware local message passing with system-wide information exchange. A single GVN establishes two-hop communication paths among all physical buses while preserving electrical branch characteristics. Simulation results on the IEEE 14- and 39-bus systems demonstrate that GVN augmentation substantially reduces prediction errors and the sensitivity of these errors to message-passing depth. For each voltage-state prediction target on both systems, the highest mean absolute error (MAE) among the evaluated GVN models is lower than the lowest baseline MAE. The five-layer GVN models, selected based on validation loss, reduce PQ-bus voltage-angle MAE by 30.08% and 70.19% relative to the seven- and nine-layer baselines, respectively. The selected GVN models also reduce the mean absolute mismatches in active and reactive power injection, indicating improved physical consistency with fewer message-passing layers.**

## I. INTRODUCTION

AC power flow (PF) analysis is fundamental to power system planning, operation, and security assessment. Conventional methods, including Gauss–Seidel [1], Newton–Raphson [2], and fast-decoupled load flow [3], solve nonlinear PF equations but may encounter computational or convergence challenges under certain operating conditions. The holomorphic embedding load-flow method [4] provides an alternative approach. Nevertheless, repeated AC PF calculations over numerous operating scenarios remain computationally demanding. To improve efficiency, simplified formulations, including DC PF [5] and linearized PF models [6], [7], have been developed. Data-driven alternatives include regression-based linearization [8], Gaussian process models [9], deep learning [10], and physics-guided neural networks [11]. Although these approaches offer efficient PF approximations, accurately representing nonlinear electrical interactions and network-dependent relationships remains challenging.

Graph neural networks (GNNs) provide a topology-aware framework for PF prediction by representing buses as nodes and electrical branches as edges. Wang et al. [12] applied graph convolution to probabilistic PF analysis, while Lopez-Garcia and Domínguez-Navarro [13] developed a physics-informed typed GNN to represent electrical components. Lin et al. [14] proposed PowerFlowNet, combining message passing and higher-order graph convolutions for PF approximation. Subsequent studies have emphasized physical consistency, uncertainty modeling, and robustness. Su et al. [15] and Yang et al. [16] incorporated physical information into GNN-based voltage and probabilistic PF prediction. Zhang et al. [17] employed physics-informed line graphs, while Li et al. [18] introduced impedance-based representations and attention mechanisms. More recent approaches integrated linear state estimation [19], bus-type-aware masking [20], and heterogeneous graph representations with PF residuals [21]. These developments demonstrate the potential of GNNs for PF prediction, although efficiently representing long-range electrical dependencies remains an important consideration for locally connected architectures. In AC PF analysis, the sparse connectivity of electrical networks does not necessarily imply that voltage responses to variations in power injection are localized. Although the PF Jacobian inherits the sparsity of the bus-admittance matrix, its inverse is generally dense. Consequently, variations in power injection at one bus can affect voltage states at topologically distant buses. This discrepancy between the spatial extent of electrical sensitivities and the finite receptive field of local message passing presents a fundamental challenge for GNN-based AC PF prediction.

Conventional message-passing GNNs aggregate information from neighboring nodes, limiting the receptive field of a $K$-layer network to at most $K$ graph hops. Although conventional graph isomorphism networks with edge features (GINEConv) [22] can incorporate electrical branch attributes into message aggregation, information from distant buses must still propagate through successive layers. Alon and Yahav [23] identified over-squashing as a potential limitation of long-range information propagation. Increasing GNN depth also introduces additional computational costs without guaranteeing proportional improvements in prediction accuracy. Global virtual nodes provide an alternative communication mechanism, as investigated by Southern et al. [24]. Related approaches have been applied to optimal PF (OPF), including virtual node splitting [25], local–global message passing [26], and heterogeneous graph learning with global attention [27]. These OPF-oriented approaches address objectives and constraints that differ from those of conventional AC PF prediction. For direct AC PF prediction, the relationship among electrical sensitivities, message-passing depth, and voltage prediction accuracy warrants further investigation. In particular, it remains important to determine whether explicit global information exchange can improve prediction accuracy beyond what is achieved by increasing local message-passing depth alone, and how sensitive the resulting predictions are to the choice of network depth. Furthermore, since accurate voltage-state predictions do not This work was partly supported by the National Science and Technology Council of Taiwan under Contract No. NSTC 115–2221–E–110–061–MY2 and No. NSTC 115–2218–E–110–002.

Jen-Hao Teng and Kuan-Yu Lin are with the Department of Electrical Engineering, National Sun Yat-Sen University, Kaohsiung, Taiwan (e-mail: jhteng@ee.nsysu.edu.tw, bettylin633@gmail.com).

necessarily ensure satisfaction of the nonlinear AC PF equations, the corresponding active and reactive power injection mismatches must also be examined.

To address these issues, this paper proposes a GINEConv framework enhanced with a global virtual node (GVN) for AC PF prediction. The proposed framework integrates branch-dependent local message passing with system-wide information exchange and is investigated from both analytical and numerical perspectives. The main contributions of this paper are summarized as follows:

- **GVN-enhanced AC PF prediction:** An edge-aware GINEConv framework integrates branch-dependent local message passing with system-wide information exchange. A single GVN establishes two-hop communication paths among all buses while preserving electrical branch characteristics, bus-type-specific conditions, and the original network topology.
- **Theoretical analysis of electrical sensitivities and prediction error bounds:** The inverse PF Jacobian relates electrical sensitivities to the finite receptive field of local GNNs. A conditional lower bound on the mean absolute prediction error is derived for scenarios with identical local inputs but different reference-voltage states, thereby characterizing the structural limitations of local message passing.
- **Depth sensitivity and physical consistency:** GVN augmentation substantially reduces prediction errors and their sensitivity to message-passing depth. Every evaluated GVN model outperforms all tested baselines across all three voltage targets on both systems. PQ-bus angle prediction improves even with full baseline receptive-field coverage. The selected GVN models also reduce the mean absolute active and reactive power injection mismatches while using fewer layers.

The remainder of this paper is organized as follows. Section II presents the AC PF formulation and baseline GINEConv model. Section III introduces the GVN-enhanced architecture and analyzes the relationship between PF sensitivities and message-passing depth. Section IV evaluates prediction accuracy, depth sensitivity, and physical consistency. Section V concludes the paper.

## II. AC PF Formulation and Baseline GNN Model

### *A. AC PF Formulation and Graph Representation*

AC PF analysis determines the steady-state bus voltages from specified net power injections and voltage setpoints. For an $N_B$-bus network, the active and reactive power injections at bus i are expressed as

$$P_i = \sum_{j=1}^{\mathrm{N_B}} V_i V_j \left[ G_{ij} \cos(\theta_i - \theta_j) + B_{ij} \sin(\theta_i - \theta_j) \right] \tag{1a}$$

$$Q_i = \sum_{j=1}^{\mathrm{N_B}} V_i V_j \left[ G_{ij} \sin(\theta_i - \theta_j) - B_{ij} \cos(\theta_i - \theta_j) \right] \tag{1b}$$

where $N_B$ is the number of physical buses, $P_i$ and $Q_i$ are the net active and reactive power injections at bus $i$, respectively, with positive injections defined as generation minus load. $V_i$ and $\theta_i$ denote the voltage magnitude and phase angle at bus $i$, respectively, and $G_{ij}$ and $B_{ij}$ are the real and imaginary components of the $(i,j)$ entry of the bus-admittance matrix, respectively.

Although (1a) and (1b) involve local electrical connections, their simultaneous solution establishes system-wide voltage dependencies. In conventional AC PF analysis, the slack bus specifies the voltage magnitude and reference angle, PV buses specify active power injections and voltage magnitudes, and PQ buses specify active and reactive power injections. Accordingly, the unknown voltage states consist of voltage magnitudes at PQ buses and voltage angles at both PQ and PV buses. For GNN-based AC PF prediction, each system is mapped to a directed graph $G = (\mathcal{V}, \mathcal{E})$, where $\mathcal{V}$ denotes the set of physical buses and $\mathcal{E}$ denotes the set of directed edges representing transmission lines and transformers. Each physical branch is represented by two directed edges, $(i,j)$ and $(j,i)$, allowing information to propagate in both directions. These edge directions define message-passing connectivity independently of the actual direction of power flow. The six-dimensional feature vector for bus $i$ comprises active power, reactive power, and voltage magnitude inputs, together with one-hot indicators for slack, PV, and PQ bus types, as expressed in (2).

$$\mathbf{x}_i = \left[ P_i^{in}, Q_i^{in}, V_i^{in}, ID_i^{SLK}, ID_i^{PV}, ID_i^{PQ} \right]^{\mathrm{T}} \tag{2}$$

where $P_i^{in}$, $Q_i^{in}$, and $V_i^{in}$ denote the active power, reactive power, and voltage magnitude inputs, respectively, assigned according to the bus type. $ID_i^{SLK}$, $ID_i^{PV}$, and $ID_i^{PQ}$ are the corresponding binary bus-type indicators for the slack, PV, and PQ buses, respectively.

To preserve branch information, each directed edge from bus $i$ to bus $j$ is assigned the following three-dimensional feature vector:

$$\boldsymbol{\kappa}_{i \to j} = \left[ g_{ij} \quad b_{ij} \quad tp_{ij} \right]^T \tag{3}$$

where $g_{ij}$ and $b_{ij}$ denote the series conductance and susceptance of the physical branch connecting buses $i$ and $j$, respectively, and $tp_{ij}$ represents the directional transformer tap feature. The two directed edges associated with a physical branch share the same series conductance and susceptance. For transformers, opposite signs are assigned to the tap features in the two directions to identify the tap location. The sign serves exclusively as a directional indicator and does not imply a negative physical tap ratio.

### *B. Bus-Type-Specific Inputs and Prediction Targets*

To avoid exposing unknown PF states to the predictor, the node features are grouped by bus type. Only the specified quantities are retained, while unspecified entries are replaced with fixed placeholders as defined in (4).

$$\mathbf{x}_i = \begin{cases} \left[ 0, 0, V_i^{set}, 1, 0, 0 \right]^T, & \textit{Slack Bus} \\ \left[ P_i^{set}, 0, V_i^{set}, 0, 1, 0 \right]^T, & \textit{PV Bus} \\ \left[ P_i^{set}, Q_i^{set}, 1.0, 0, 0, 1 \right]^T, & \textit{PQ Bus} \end{cases} \tag{4}$$

where $P_i^{set}$ and $Q_i^{set}$ denote the specified net active and reactive power injections, respectively, and $V_i^{set}$ denotes the specified voltage magnitude. Zero-valued placeholders replace unspecified power injections, whereas a nominal voltage magnitude of 1.0 p.u. is assigned to PQ buses. This representation prevents information leakage from unknown PF states while preserving the specified operating conditions.

The reference voltage states obtained from conventional AC PF calculations are defined as (5).

$$\mathbf{y}_i = \left[ V_i^{PF}, \theta_i^{PF} \right]^T \tag{5}$$

where the superscript *PF* denotes the reference AC PF solution. The corresponding predicted voltage-state vector is denoted by $\widehat{\mathbf{y}}_i = \left[\widehat{V}_i, \widehat{\theta}_i\right]^T$.

Since the required unknowns differ by bus type, the bus-type-specific output mask ($\mathbf{M}_i$) is defined as

$$\mathbf{M}_i = \begin{cases} [0,0]^T, & \textit{Slack Bus} \\ [0,1]^T, & \textit{PV Bus} \\ [1,1]^T, & \textit{PQ Bus} \end{cases} \tag{6}$$

The first and second entries of $\mathbf{M}_i$ correspond to voltage magnitude and phase angle, respectively. Only entries with a mask value of one contribute to the supervised loss and voltage prediction error evaluation. Accordingly, the prediction targets are consistent with the unknown voltage states in conventional AC PF analysis. Continuous input features are normalized using statistics calculated exclusively from training samples, as expressed in (7)

$$\tilde{z} = \frac{z - \mu_z^{train}}{\sigma_z^{train}} \tag{7}$$

where $z$ and $\tilde{z}$ denote the original and standardized quantities, respectively, and $\mu_z^{train}$ and $\sigma_z^{train}$ are the corresponding training-set mean and standard deviation. Continuous node and edge features are standardized separately, while binary indicators remain unchanged. Target statistics are computed exclusively from voltage quantities selected by the output masks in (6). The same training-derived statistics are applied to all data sets. For notational simplicity, the standardized node and edge features are subsequently denoted by their original symbols.

### *C. Edge-Aware Local Message Passing*

Based on the constructed power system graph, a GINEConv model is employed as the baseline predictor for AC PF analysis. Fig. 1 shows the neighborhood-based message aggregation and node embedding update using a six-bus power system. Taking bus 2 as an example, messages from its neighboring buses 1, 3, and 5 are aggregated and then combined with bus 2's embedding, as illustrated in Fig. 1(b). The message and update operations at layer $k$ are

$$\begin{aligned} \mathbf{m}_i^{(k)} &= \sum_{j \in N(i)} \mathbf{\Phi}^{(k)}\left(\mathbf{h}_i^{(k)}, \mathbf{h}_j^{(k)}, \boldsymbol{\kappa}_{j \to i}\right) \\ \mathbf{h}_i^{(k+1)} &= \boldsymbol{\psi}^{(k)}\left(\mathbf{h}_i^{(k)}, \mathbf{m}_i^{(k)}\right) \end{aligned} \tag{8}$$

where $k=0\sim K\text{-}1$ is the layer index, $K$ is the total number of message-passing layers, and $\mathbf{h}_i^{(k)}$ is the hidden representation of bus $i$ at layer $k$. The initial embedding $\mathbf{h}_i^{(0)}$ is obtained by encoding the node feature vector $\mathbf{x}_i$. $N(i)$ denotes the set of physical neighbors of bus $i$, and $\mathbf{m}_i^{(k)}$ is the aggregated message. The functions $\mathbf{\Phi}^{(k)}$ and $\boldsymbol{\psi}^{(k)}$ denote the message and update functions, respectively. In Fig. 1(b), $\mathbf{m}_{j \to i}^{(k)}$ denotes the individual message generated by the message function $\mathbf{\Phi}^{(k)}$ from neighboring bus $j$ to bus $i$.

The edge-aware GINEConv update is

$$\begin{aligned} \overline{\mathbf{h}}_i^{(k+1)} &= \text{MLP}^{(k)}((1+\epsilon^{(k)})\mathbf{h}_i^{(k)} \\ &\quad + \sum_{j \in N(i)} \text{ReLU}\left(\mathbf{h}_j^{(k)} + \mathbf{W}_e^{(k)} \boldsymbol{\kappa}_{j \to i} + \mathbf{b}_e^{(k)}\right)) \end{aligned} \tag{9a}$$

$$\mathbf{h}_i^{(k+1)} = \mathbf{h}_i^{(k)} + \sigma(\text{LN}(\overline{\mathbf{h}}_i^{(k+1)})) \tag{9b}$$

where $\text{MLP}^{(k)}$ denotes the multilayer perceptron at layer $k$, and $\epsilon^{(k)}$ controls the contribution of the target bus embedding. $\mathbf{W}_e^{(k)}$ and $\mathbf{b}_e^{(k)}$ are the weight matrix and bias vector of the edge feature projection, respectively, which map the three-dimensional edge features into the hidden feature space of dimension. The rectified linear unit (ReLU) introduces nonlinearity into message aggregation. The intermediate embedding $\overline{\mathbf{h}}_i^{(k+1)}$ is subsequently processed by layer normalization $\text{LN}(\bullet)$ and the LeakyReLU activation function $\sigma(\bullet)$. A residual connection adds the preceding embedding $\mathbf{h}_i^{(k)}$ to obtain the updated embedding $\mathbf{h}_i^{(k+1)}$.

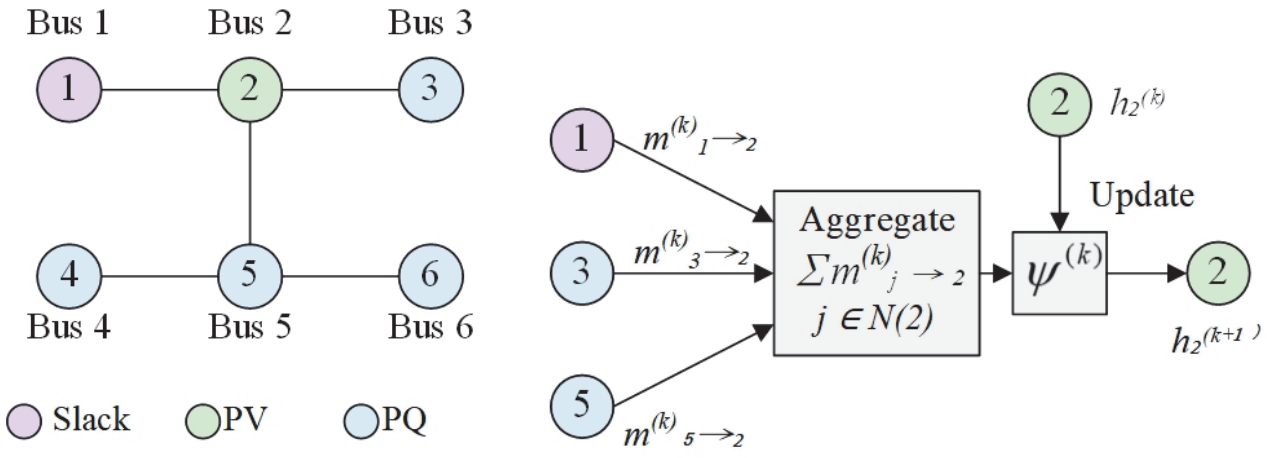

(a) 6-bus system (b) Local message passing

Fig. 1. Illustration of neighborhood-based message aggregation and node embedding update.

After $K$ GINEConv layers, a node-wise prediction head maps the final embedding to the standardized voltage states, which are subsequently inverse-transformed for performance evaluation. In the baseline model, information propagates exclusively through physical branches, thereby restricting each bus's receptive field to its $K$-hop neighborhood. For example, in Fig. 1(a), information from bus 6 must traverse buses 5 and 2 to reach bus 1, requiring at least three message-passing layers. However, electrical sensitivities can extend beyond the receptive field provided by a given network depth. This limitation motivates the global information exchange mechanism and the sensitivity analysis presented in Section III.

## III. GLOBAL VIRTUAL NODE-ENHANCED GINECONV MODEL

### *A. Global Virtual Node Augmentation and Feature Representation*

In the baseline model, a change in power injection can affect a distant bus prediction only after messages have traversed the intervening branches. To shorten these paths, we connect a single global virtual node (GVN) $g$ bidirectionally to every physical bus, as shown in Fig. 2(a). For a set $\mathcal{V}$ of $N_B$ physical buses, the augmented node set $\mathcal{V}_A$ is defined as

$$\mathcal{V}_A = \mathcal{V} \cup \{g\}, \quad |\mathcal{V}_A| = N_B + 1 \tag{10}$$

The GVN participates only in message passing and leaves the bus admittance matrix and the reference AC PF solution unchanged. Each physical bus $i$ has two virtual edges, $(i,g)$ and $(g,i)$. The augmented edge set is

$$\mathcal{E}_A = \mathcal{E} \cup \mathcal{E}_g, \quad |\mathcal{E}_g| = 2N_B \tag{11a}$$

$$\mathcal{E}_g = \{(i,g),(g,i) | \ i \in \mathcal{V}\} \tag{11b}$$

where $\mathcal{E}_g$ denotes the set of directed virtual edges. The augmented graph $G_A = (\mathcal{V}_A, \mathcal{E}_A)$ contains $N_B+1$ nodes and additional $2N_B$ directed edges.

Let $d_G(i,j)$ and $d_{G_A}(i,j)$ denote the shortest-path distances between physical buses $i$ and $j$ in the original and augmented graphs, respectively. Both graphs have paired directed edges, so these distances are symmetric. Retaining all physical branches and adding a two-hop path through $g$ gives

$$d_{G_A}(i,j) = \min\{d_G(i,j), 2\}, \quad i,j \in \mathcal{V} \tag{12}$$

In Fig. 2(b), the shortest physical path from bus 1 to bus 6 traverses buses 2 and 5. The path through $g$ takes two hops. By (12), adjacent buses remain one hop apart, and the distance between any two physical buses is at most two hops in $G_A$.

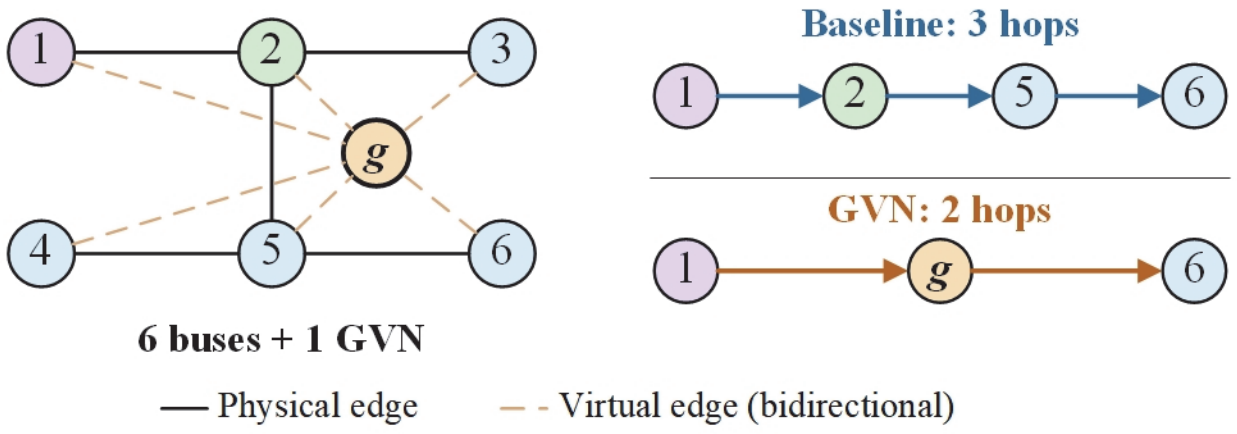

(a) Augmented graph (b) Message paths

Fig. 2. GVN augmentation and message paths from bus 1 to bus 6.

The augmented graph retains the six bus features in (2) and the output masks in (6). A seventh input distinguishes the GVN from physical buses. For each physical bus $i$, the augmented feature vector is

$$\mathbf{x}_{i,A} = \left[\mathbf{x}_i^T, 0\right]^T \tag{13}$$

The corresponding input vector for the GVN is

$$\mathbf{x}_{g,A} = [0,0,0,0,0,0,1]^T \tag{14}$$

Physical edges retain the series conductance, series susceptance, and directional tap feature in (3). Virtual edges carry no electrical parameters. The augmented edge features are

$$\boldsymbol{\kappa}_{i \to j,A} = \begin{cases} \boldsymbol{\kappa}_{i \to j}, & (i,j) \in \mathcal{E} \\ \mathbf{0}_3, & (i,j) \in \mathcal{E}_g \end{cases} \tag{15}$$

Where $A$ denotes the augmented graph, and $\mathbf{0}_3$ is a three-dimensional zero vector. The GVN has no physical voltage states. Its placeholder target and output mask are

$$\mathbf{y}_g = [0,0]^T, \quad \mathbf{M}_g = [0,0]^T \tag{16}$$

The zero mask excludes the GVN from the loss and error metrics. The standardization in (7) uses training statistics for physical buses and branches, with (6) applied to the targets. The zeros in (14) and (15) specify values in the standardized input space. Binary indicators remain unchanged.

## *B. Integration of Local and Global Message Passing*

For a virtual edge, the affine projection in (9a) reduces to its bias because $\mathbf{W}_e^{(k)}\mathbf{0}_3 = 0$. At layer $k$, each physical bus $i$ receives the same message from the GVN in addition to its local aggregate. The combined message is

$$\mathbf{m}_{i,A}^{(k)} = \mathbf{m}_{i,loc}^{(k)} + \mathrm{ReLU}(\mathbf{h}_g^{(k)} + \mathbf{b}_e^{(k)}) \tag{17}$$

where $\mathbf{m}_{i,A}^{(k)}$ is the aggregate at bus $i$, $\mathbf{m}_{i,loc}^{(k)}$ is the contribution from its physical neighbors, and $\mathbf{h}_g^{(k)}$ is the GVN embedding at the start of layer $k$.

The local term retains the branch-dependent messages of the baseline model and is given by

$$\mathbf{m}_{i,loc}^{(k)} = \sum_{j \in N(i)} \mathrm{ReLU}(\mathbf{h}_j^{(k)} + \mathbf{W}_e^{(k)}\boldsymbol{\kappa}_{j \to i} + \mathbf{b}_e^{(k)}) \tag{18}$$

where $N(i)$ is the set of physical neighbors of bus $i$.

In parallel, the GVN aggregates the hidden states of all physical buses using the same edge projection, giving

$$\mathbf{m}_g^{(k)} = \sum_{j \in \mathcal{V}} \mathrm{ReLU}(\mathbf{h}_j^{(k)} + b_e^{(k)}) \tag{19}$$

where $\mathbf{m}_g^{(k)}$ is the incoming message aggregate at $g$ in layer $k$.

Each physical bus uses (17) and the GVN uses (19) in place of the sum in (9a). Both retain the self-feature term and apply the multilayer perceptron in (9a), followed by the residual update in (9b). The shared global message can produce different updates across buses because each bus has its own embedding and local aggregate. Under synchronous updates, the GVN uses (19) at layer $k$ to compute $\mathbf{h}_g^{(k+1)}$. This embedding enters (17) at layer $k+1$, so information from one physical bus can reach another through the GVN in two layers.

## *C. AC Power Flow Sensitivities and Message-Passing Depth*

Consider small changes in specified power injections with bus types, network parameters, and voltage setpoints held fixed. At an operating point where the reduced AC PF Jacobian $\mathbf{J}$ is nonsingular, linearizing (1a) and (1b) gives

$$\begin{bmatrix} \Delta\boldsymbol{\theta} \\ \Delta\mathbf{V} \end{bmatrix} \approx \mathbf{J}^{-1} \begin{bmatrix} \Delta\mathbf{P} \\ \Delta\mathbf{Q} \end{bmatrix}, \quad \mathbf{J} = \begin{bmatrix} \dfrac{\partial\mathbf{P}}{\partial\boldsymbol{\theta}} & \dfrac{\partial\mathbf{P}}{\partial\mathbf{V}} \\ \dfrac{\partial\mathbf{Q}}{\partial\boldsymbol{\theta}} & \dfrac{\partial\mathbf{Q}}{\partial\mathbf{V}} \end{bmatrix} \tag{20}$$

where $\Delta\boldsymbol{\theta}$ and $\Delta\mathbf{P}$ denote changes in voltage angles and active power injections at PV and PQ buses, respectively. The vectors $\Delta\mathbf{V}$ and $\Delta\mathbf{Q}$ denote changes in voltage magnitudes and reactive power injections at PQ buses, respectively. The slack-bus voltage remains fixed. The reduced AC PF Jacobian $\mathbf{J}$ inherits the sparsity of the physical network, whereas its inverse $\mathbf{J}^{-1}$ is generally dense. Consequently, electrical sensitivities such as $\partial\theta_i / \partial P_j$ and $\partial V_i / \partial Q_j$ can be nonzero even when buses $i$ and $j$ are several branches apart.

In the baseline model, the encoder, layer normalization, and prediction head are assumed to operate independently at each bus. With fixed branch features and standardization statistics, each update in (9a) and (9b) extends the receptive field by at most one physical hop. By induction, the prediction $\hat{\mathbf{y}}_i$ after $K$ layers depends only on inputs within $K$ hops of bus $i$. Hence, wherever the derivative exists,

$$\frac{\partial\hat{\mathbf{y}}_i}{\partial\mathbf{x}_j} = \mathbf{0}, \qquad d_G(i,j) > K \tag{21}$$

Consider two scenarios $a$ and $b$ that differ only in the specified active power injection at a bus $j$ with $d_G(i,j) > K$. At a non-slack bus $i$, the baseline receives identical inputs throughout its receptive field and therefore yields $\hat{\theta}_i^{(a)} = \hat{\theta}_i^{(b)}$. By (20), the reference angles $\theta_i^{(a)}$ and $\theta_i^{(b)}$ can differ. Applying the triangle inequality to the two errors gives

$$\frac{\left|\hat{\theta}_i^{(a)} - \theta_i^{(a)}\right| + \left|\hat{\theta}_i^{(b)} - \theta_i^{(b)}\right|}{2} \geq \frac{\left|\theta_i^{(a)} - \theta_i^{(b)}\right|}{2} \tag{22}$$

The bound follows directly from the common prediction and the triangle inequality and remains valid for the nonlinear AC PF reference solutions without requiring a linear approximation of the voltage response. Whenever the reference angles differ, (22) gives a positive lower bound on the mean absolute error for this pair, independent of the learned parameters. The same argument applies to PQ-bus voltage magnitudes. The bound is specific to pairs with identical local inputs and does not quantify the test-set MAE. By (12), the GVN for $K \geq 2$ ensures that information from bus $j$ can reach bus $i$ regardless of their physical separation. The two scenarios can therefore produce different predictions. The shared aggregate in (19) may still map distinct inputs to the same embedding, so two-hop connectivity alone cannot guarantee accurate voltage predictions. The distinction between bus and branch features also matters. In the first layer, physical buses incorporate branch attributes through (18), while the GVN aggregates initial bus embeddings. The GVN can collect these updated embeddings in the second layer and redistribute the branch information in the third layer. Further layers can refine the interaction between local and global features. This analysis motivates testing whether the GVN reduces the sensitivity of prediction errors to depth. Section IV compares the two models at matched depths, quantifies the relative range of test MAE across depths, and evaluates the models selected independently based on validation loss.

# IV. SIMULATION RESULTS AND DISCUSSIONS

## *A. Test Systems and Evaluation Protocol*

DIgSILENT PowerFactory [28] provided converged AC PF solutions for hourly load and generation profiles on the IEEE 14-bus [29] and 39-bus [30] systems in Figs. 3 and 4. The 14-bus data set contained 2,880 scenarios (1,728 training, 576 validation, and 576 test). The 39-bus data set contained 14,520 scenarios (8,760 training, 2,880 validation, and 2,880 test). Within each system, all models used the same disjoint splits and training-set statistics. The baseline and GVN models are computed at K = 3, 5, and 7 on the 14-bus system, and at K = 5, 7, and 9 on the 39-bus system. Both models used 256 hidden features, three edge features, and two outputs per physical bus. The GVN indicator in (13) and (14) increased the node input dimension from six to seven. Both architectures retained the same physical branch attributes. The GVN used the virtual edges in (15) solely for message passing.

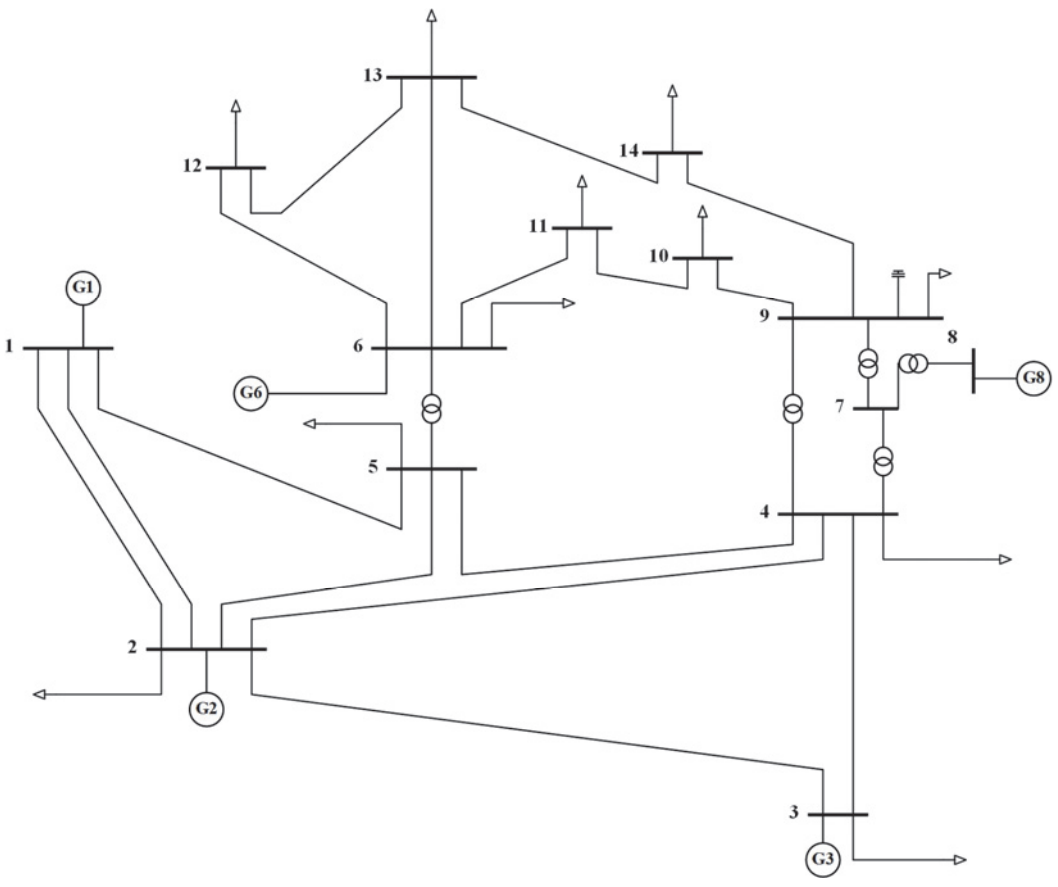

Fig. 3. Single-line diagram of the IEEE 14-bus system.

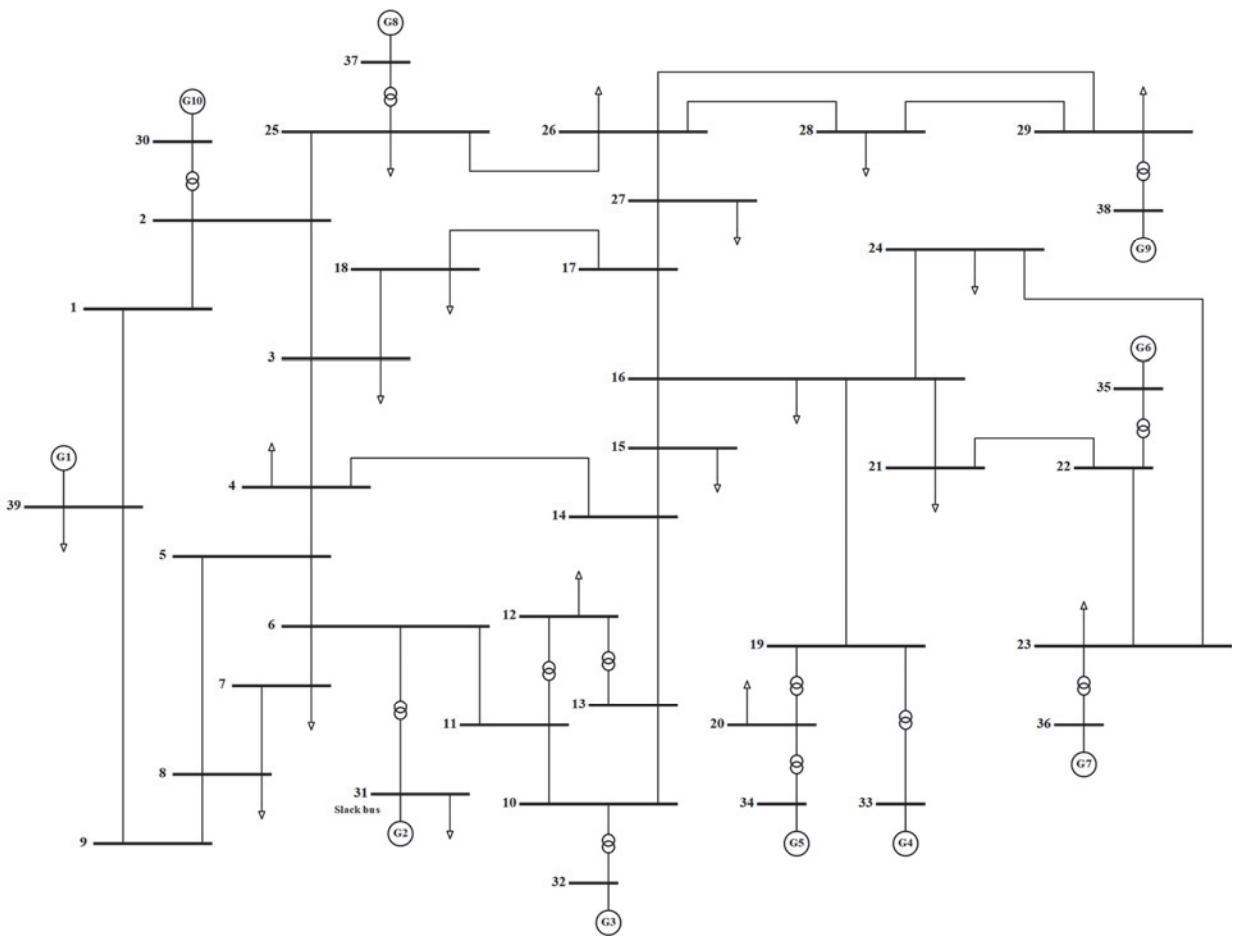

Fig. 4. Single-line diagram of the IEEE 39-bus New England system.

The bus-type masks in (6) and (16) restricted the loss to unknown voltage states at physical buses. The mean squared error (MSE) assigned weights of 1.0 and 10.0 to standardized voltage magnitudes and angles, respectively. All models were trained with Adam, an initial learning rate of 0.001, a batch size of 64, and a random seed of 42. The learning rate was halved after 50 epochs. The training limit was 2,001 epochs, with an early-stopping patience of 200 epochs. The matched-depth comparison evaluates the effect of GVN augmentation at a fixed K. For the second comparison, we selected the depth with the lowest weighted validation loss for each architecture and system separately. Test cases were held out for evaluation.

For each target quantity $q$, we computed the mean absolute error (MAE) and root mean square error (RMSE) after inverse standardization as

$$MAE_q = \frac{1}{N_q} \sum_{n=1}^{N_q} \left| y_{q,n} - \hat{y}_{q,n} \right| \tag{23a}$$

$$RMSE_q = \sqrt{\frac{1}{N_q} \sum_{n=1}^{N_q} (y_{q,n} - \hat{y}_{q,n})^2} \tag{23b}$$

where $N_q$ counts the test bus–scenario pairs for $q$, and $y_{q,n}$ and $\hat{y}_{q,n}$ are the reference and predicted values for pair $n$, respectively. The voltage magnitude (VM) in p.u. at PQ buses and the voltage angle (VA) in degrees at PQ and PV buses are compared separately.

## *B. Voltage Prediction Accuracy and Power Injection Mismatches*

Tables I and II show lower GVN test MAE and RMSE in all 18 matched comparisons (two systems, three depths, and three targets). Percentage reductions use the baseline MAE at the same depth. The largest percentage reductions in angle MAE occurred at the shallowest tested depth. At $K = 3$ on the 14-bus system, PQ- and PV-bus angle MAEs fell by 81.40% and 83.45%, respectively. At $K = 5$ on the 39-bus system, the corresponding reductions were 96.89% and 97.35%. At $K = 9$, the GVN still reduced the respective MAEs by 70.91% and 75.55%.

TABLE I
TEST ERRORS ON THE IEEE 14-BUS SYSTEM

| $K$ | Quantity | Baseline MAE | GVN MAE | MAE reduction | Baseline RMSE | GVN RMSE |
| --- | --- | --- | --- | --- | --- | --- |
| 3 | PQ VM | 0.001322 | 0.000384 | **70.96%** | 0.001810 | 0.000571 |
| 3 | PQ VA | 0.193137 | 0.035927 | **81.40%** | 0.292292 | 0.060907 |
| 3 | PV VA | 0.177273 | 0.029332 | **83.45%** | 0.276767 | 0.051077 |
| 5 | PQ VM | 0.000451 | 0.000352 | **22.05%** | 0.000675 | 0.000509 |
| 5 | PQ VA | 0.053748 | 0.035132 | **34.64%** | 0.085106 | 0.057736 |
| 5 | PV VA | 0.040938 | 0.029458 | **28.04%** | 0.068724 | 0.052738 |
| 7 | PQ VM | 0.000431 | 0.000384 | **10.99%** | 0.000629 | 0.000568 |
| 7 | PQ VA | 0.050249 | 0.036497 | **27.37%** | 0.079055 | 0.061540 |
| 7 | PV VA | 0.040478 | 0.029955 | **26.00%** | 0.066016 | 0.052880 |

TABLE II
TEST ERRORS ON THE IEEE 39-BUS SYSTEM

| $K$ | Quantity | Baseline MAE | GVN MAE | MAE reduction | Baseline RMSE | GVN RMSE |
| --- | --- | --- | --- | --- | --- | --- |
| 5 | PQ VM | 0.001484 | 0.000224 | **84.92%** | 0.001959 | 0.000290 |
| 5 | PQ VA | 0.930831 | 0.028941 | **96.89%** | 1.214974 | 0.038277 |
| 5 | PV VA | 1.276734 | 0.033862 | **97.35%** | 1.639546 | 0.044749 |
| 7 | PQ VM | 0.001309 | 0.000265 | **79.76%** | 0.001705 | 0.000344 |
| 7 | PQ VA | 0.415158 | 0.030936 | **92.55%** | 0.593025 | 0.040789 |
| 7 | PV VA | 0.856940 | 0.038361 | **95.52%** | 1.120984 | 0.050724 |
| 9 | PQ VM | 0.000541 | 0.000262 | **51.48%** | 0.000728 | 0.000343 |
| 9 | PQ VA | 0.097072 | 0.028235 | **70.91%** | 0.141730 | 0.037768 |
| 9 | PV VA | 0.141560 | 0.034614 | **75.55%** | 0.206893 | 0.046099 |

Figs. 5–8 plot training (blue) and validation (orange) losses on logarithmic scales. Axis limits vary across panels. On the 14-

bus system, baseline validation loss plateaued near 0.14 at three layers and approached 0.01 at five and seven layers (Fig. 5). Fig. 6 shows that all three GVN models approached 0.005. At five layers, the baseline had a lower final training loss but a higher validation loss than the GVN, as illustrated in Figs. 5(b) and 6(b). On the 39-bus system, Figs. 7(a) and 7(b) indicate that the baseline validation loss plateaued despite falling training loss at five and seven layers, and Fig. 7(c) shows that the nine-layer baseline reached a validation loss below 0.01. All three GVN models reached values below 0.001, as illustrated in Fig. 8.

To assess physical consistency, the net injections from (1a) and (1b) are reconstructed using the predicted voltage states, the specified slack-bus voltage and PV-bus voltage magnitudes, and the physical bus admittance matrix. Table III reports the MAE and RMSE of the differences between reconstructed and specified injections in p.u. on a 100-MVA base. We evaluated active power ($P$) at PV and PQ buses and reactive power ($Q$) at PQ buses. The GVN reduced both MAE and RMSE in all 12 matched-depth comparisons. At $K = 5$, the mean absolute P and Q mismatches decreased by 23.77% and 24.24%, respectively, on the 14-bus system, and by 95.48% and 84.03%, respectively, on the 39-bus system. Even at $K = 9$ on the 39-bus system, the reductions were 47.26% and 42.79%, respectively. Individual scenarios may still exhibit relatively large mismatches, so the power balance must be checked separately.

TABLE III
INJECTION MISMATCHES ON THE IEEE 14- AND 39-BUS SYSTEMS

| $K$ | Quantity | Baseline MAE | GVN MAE | MAE reduction | Baseline RMSE | GVN RMSE |
|---|---|---|---|---|---|---|
| **IEEE 14-Bus System** | | | | | | |
| 3 | $P$ | 0.024816 | 0.005691 | **77.07%** | 0.036997 | 0.009831 |
| 3 | $Q$ | 0.024106 | 0.006137 | **74.54%** | 0.035169 | 0.009930 |
| 5 | $P$ | 0.006086 | 0.004639 | **23.77%** | 0.010123 | 0.007698 |
| 5 | $Q$ | 0.007195 | 0.005451 | **24.24%** | 0.011950 | 0.008722 |
| 7 | $P$ | 0.005717 | 0.005090 | **10.97%** | 0.009545 | 0.008460 |
| 7 | $Q$ | 0.006841 | 0.006106 | **10.74%** | 0.010954 | 0.010173 |
| **IEEE 39-Bus System** | | | | | | |
| 5 | $P$ | 1.378339 | 0.062246 | **95.48%** | 2.264889 | 0.097880 |
| 5 | $Q$ | 0.260935 | 0.041681 | **84.03%** | 0.382944 | 0.059874 |
| 7 | $P$ | 0.968753 | 0.063499 | **93.45%** | 1.656371 | 0.099082 |
| 7 | $Q$ | 0.204715 | 0.046558 | **77.26%** | 0.297553 | 0.065280 |
| 9 | $P$ | 0.111004 | 0.058545 | **47.26%** | 0.167161 | 0.091802 |
| 9 | $Q$ | 0.083098 | 0.047541 | **42.79%** | 0.126008 | 0.067368 |

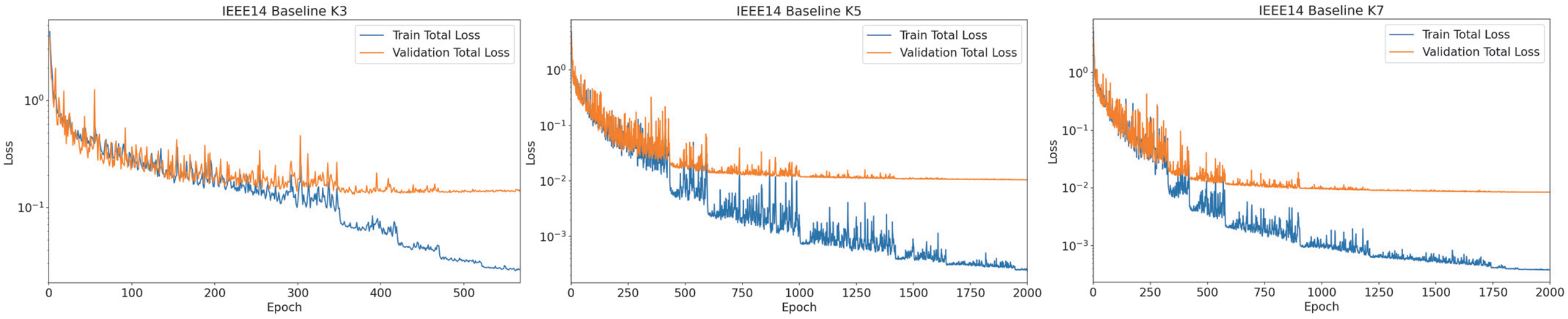

(a) $K = 3$ (b) $K = 5$ (c) $K = 7$

Fig. 5. Training and validation loss of the baseline GINEConv model on the IEEE 14-bus system.

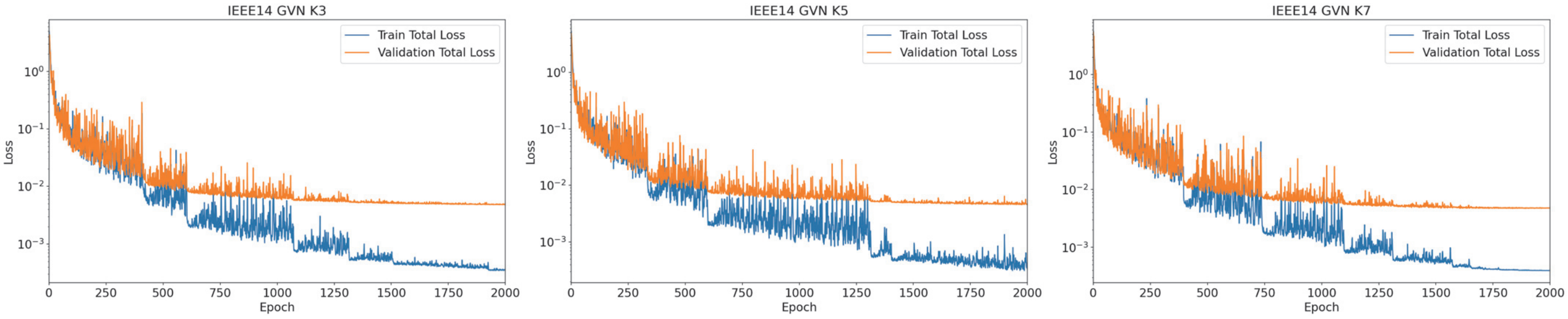

(a) $K = 3$ (b) $K = 5$ (c) $K = 7$

Fig. 6. Training and validation loss of the GVN-enhanced GINEConv model on the IEEE 14-bus system.

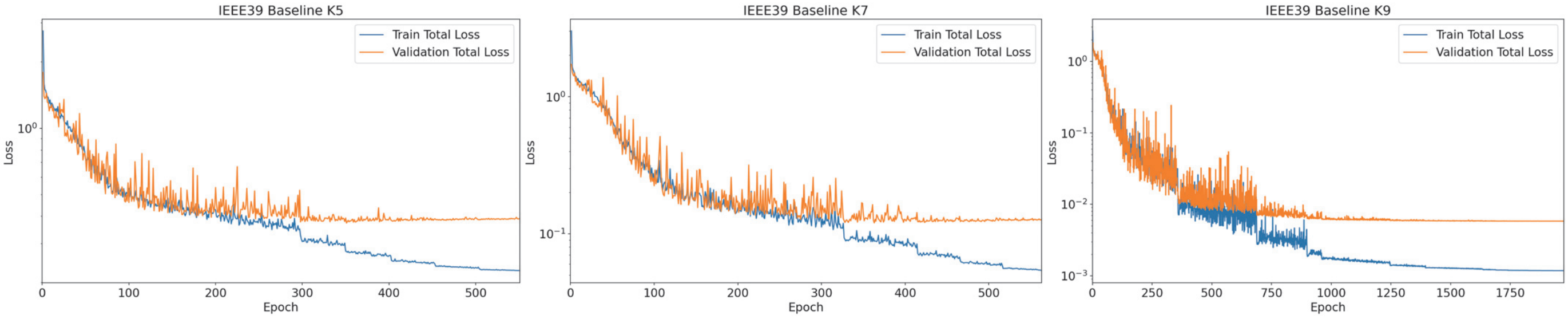

(a) $K = 5$ (b) $K = 7$ (c) $K = 9$

Fig. 7. Training and validation loss of the baseline GINEConv model on the IEEE 39-bus system.

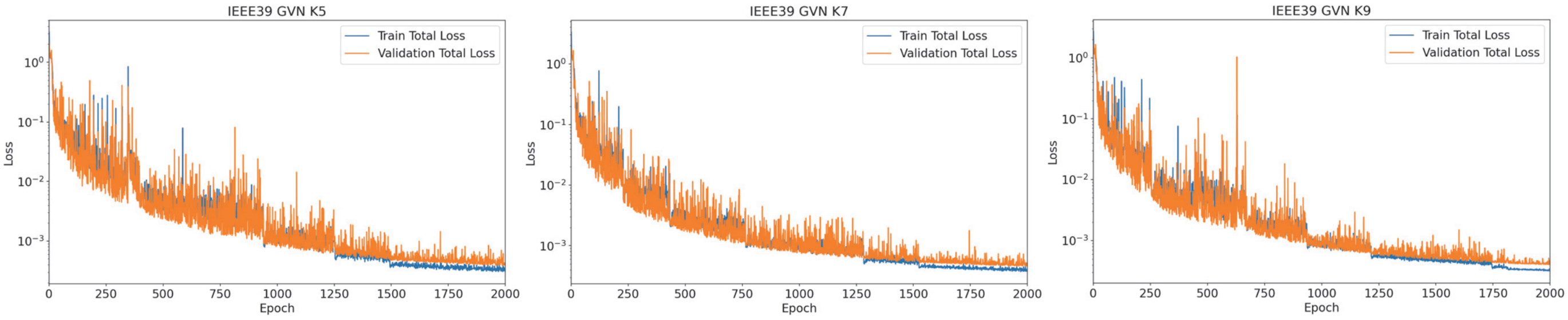

(a) $K = 5$ (b) $K = 7$ (c) $K = 9$

Fig. 8. Training and validation loss of the GVN-enhanced GINEConv model on the IEEE 39-bus system.

### *C. Depth Sensitivity and Model Selection*

Fig. 9 shows how the test MAE of PQ-bus angles varied with depth. For the 14-bus baseline, the MAE fell from 0.193137° to 0.053748° between three and five layers, then decreased by only 0.003499° at seven layers. For the 39-bus baseline, the MAE fell from 0.930831° to 0.415158° and then to 0.097072° as the depth increased from 5 to 7 and 9 layers. To quantify the restriction in (21), we counted unordered pairs of distinct non-slack buses more than $K$ hops apart. The shortest paths on the full graphs in Figs. 3 and 4, assigning one hop to each line or transformer are computed. These counts measure reachability independently of electrical sensitivity. The 14-bus graph has a diameter of five hops. At 3 layers, 8 of 78 non-slack bus pairs lie beyond the baseline receptive field. At 5 and 7 layers, all pairs are reachable. The 39-bus graph has a diameter of ten hops. Of 703 non-slack bus pairs, 263, 65, and 1 remain beyond the baseline receptive field at layers 5, 7, and 9, respectively. By (12), all pairs are reachable within two hops through the GVN.

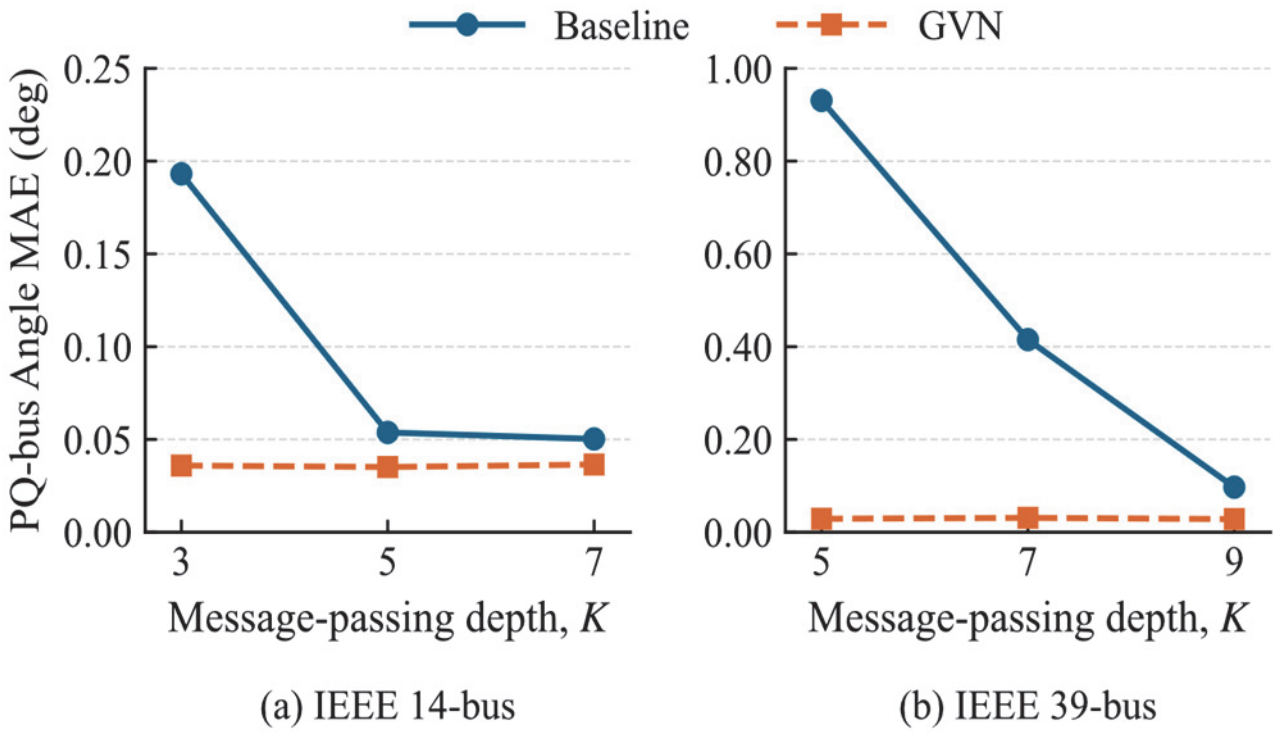

Fig. 9. Test PQ-bus voltage-angle MAE versus message-passing depth. The two systems use different vertical scales.

Buses 8 and 12 in Fig. 3 illustrate the bound in Section III-C. They are five hops apart. With three local layers, changing only the specified active power injection at bus 12 does not affect the predicted angle at bus 8. By (22), the mean absolute error over these two scenarios is at least half the absolute change in the reference angle. The test MAEs in (23a) pool bus–scenario pairs without matching local inputs. They do not directly test this conditional bound. The benefit of the GVN persisted even when all buses were within reach of the target. At five layers on the 14-bus graph, the baseline covered the entire network, yet adding the GVN reduced PQ-bus angle MAE by 34.64%. At nine layers on the 39-bus graph, only the two generator buses 32 and 38 remained outside each other’s receptive fields. All PQ buses thus had system-wide receptive fields at this depth. Their angle MAE still fell by 70.91% with the GVN, from 0.097072° to 0.028235 °. At full coverage, the distance condition in (21) no longer holds for these targets. The GVN still shortens paths and provides the shared aggregate in (17)–(19). The comparisons do not isolate the contributions of these two effects.

For each model and system, let $E_q(K)$ denote the test MAE in (23a) for quantity $q$ at depth $K$. The sensitivity to depth by the relative range $S_K(q)$ over the tested set $\mathcal{D}$ is measured as

$$S_K(q) = \frac{\max_{K \in \mathcal{D}} E_q(K) - \min_{K \in \mathcal{D}} E_q(K)}{\min_{K \in \mathcal{D}} E_q(K)} \times 100\% \tag{24}$$

where $\mathcal{D}$ is {3, 5, 7} for the 14-bus system and {5, 7, 9} for the 39-bus system. A smaller $S_K(q)$ indicates less variation relative to the minimum MAE over the tested depths.

Table IV shows a smaller relative range for every GVN target. For PQ-bus angles, the range decreased from 284.36% to 3.89% on the 14-bus system and from 858.91% to 9.57% on the 39-bus system. The corresponding absolute spans decreased from 0.142888° to 0.001365° and from 0.833759° to 0.002701°, respectively. For each target on both systems, the largest GVN MAE across depths was smaller than the smallest baseline MAE. For PQ-bus angles, the respective values were 0.036497° and 0.050249° for the 14-bus system, and 0.030936° and 0.097072° for the 39-bus system. The same ordering held for RMSE across all three targets. Thus, even the shallowest GVN outperformed the deepest baseline on each system.

TABLE IV
RELATIVE RANGE OF TEST MAE ACROSS DEPTHS (%)

| System | Model | PQ VM | PQ VA | PV VA |
|---|---|---|---|---|
| 14 | Baseline | 206.73 | 284.36 | 337.95 |
| 14 | GVN | **9.09** | **3.89** | **2.12** |
| 39 | Baseline | 174.31 | 858.91 | 801.90 |
| 39 | GVN | **18.30** | **9.57** | **13.29** |

Table V reports the depths selected by the weighted validation loss across all targets. Both GVN models used five layers, compared with seven and nine layers for the respective baselines. The selected GVN models reduced PQ-bus angle MAE by 30.08% and 70.19%, respectively. On the 39-bus system, the nine-layer GVN had a slightly lower test PQ-bus angle MAE than the five-layer GVN (0.028235° versus 0.028941°), illustrating the distinction between joint validation loss and a single test metric. Relative to the selected baselines, mean absolute $P$ and $Q$ mismatches decreased by 18.85% and 20.32% on the 14-bus system and by 43.92% and 49.84% on the 39-bus system. The validation criterion used only voltage errors, so the lower injection mismatches provide a separate check of physical consistency. The results describe the tested depths and a single random seed. They do not establish an optimal depth for other systems.

TABLE V
VALIDATION-BASED DEPTH SELECTION AND PQ-BUS ANGLE MAE

| System | Model | Tested $K$ | Chosen $K$ | Validation loss | Val. MAE (deg) | Test MAE (deg) |
|---|---|---|---|---|---|---|
| 14 | Baseline | 3, 5, 7 | 7 | 0.00837027 | 0.050411 | 0.050249 |
| 14 | GVN | 3, 5, 7 | **5** | 0.00451615 | 0.034744 | **0.035132** |
| 39 | Baseline | 5, 7, 9 | 9 | 0.00580038 | 0.098087 | 0.097072 |
| 39 | GVN | 5, 7, 9 | **5** | 0.00038816 | 0.029212 | **0.028941** |

## V. CONCLUSIONS

This paper proposed a GVN-enhanced GINEConv framework for AC PF prediction that enables two-hop communication among all buses while preserving electrical branch characteristics. A conditional prediction error lower bound was derived to characterize the structural limitation of local message passing. Simulation results demonstrated that GVN augmentation substantially reduced prediction errors and their sensitivity to network depth. Across all three prediction targets, every evaluated GVN model outperformed all tested baselines on both systems. Improvements persisted even when the baseline receptive fields covered the entire network for PQ buses. On the IEEE 14- and 39-bus systems, the five-layer GVN models selected by validation loss reduced PQ-bus voltage-angle MAE by 30.08% and 70.19% relative to the seven- and nine-layer baselines, respectively, while also reducing the mean absolute mismatches in active and reactive power injection. Future work will investigate scalability and generalization across larger networks, varying topologies, and diverse operating conditions.

## Acknowledgment

During the preparation of this manuscript, the authors used ChatGPT (OpenAI) to assist in drafting and refining the text and Grammarly for language editing. The authors reviewed and verified all AI-assisted content and take full and sole responsibility for the original concepts, mathematical derivations, data, and final content of this manuscript.

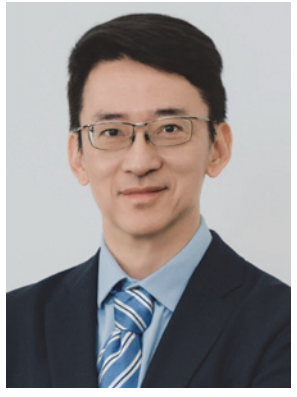

**Jen-Hao Teng (SM’11)** received his BS, MS, and Ph.D. in electrical engineering from National Sun Yat-Sen University, Kaohsiung, Taiwan, in 1991, 1993, and 1996, respectively. He was with I-Shou University from 1998 to 2010. He has been with National Sun Yat-sen University since 2011. He is a Professor in the Department of Electrical Engineering at National Sun Yat-sen University, Kaohsiung, Taiwan.

His current research interests include cyber-physical power systems, smart grid resilience, advanced distribution automation, renewable energy integration, solid-state transformers, hybrid energy storage, and AI data center power architectures.

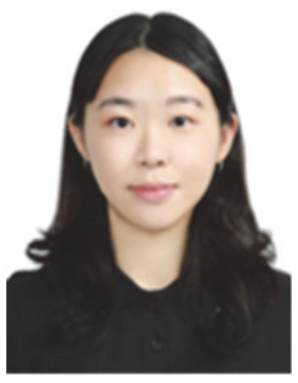

**Kuan-Yu Lin** is pursuing her MS degree in the Department of Electrical Engineering at National Sun Yat-Sen University, Kaohsiung, Taiwan.

Her research interests include power system dynamics and stability, data-driven power system analysis, graph neural networks, and machine learning-based power flow prediction.